\documentclass[aps,pra,twocolumn,superscriptaddress,longbibliography,nofootinbib]{revtex4-2}
\usepackage{amsfonts,amsmath,amssymb,epsfig}
\usepackage{epsfig}
\usepackage{graphicx}
\usepackage[dvipsnames]{xcolor}
\usepackage{color}
\usepackage{soul}

\usepackage{epstopdf}
\usepackage{array}
\usepackage{tabularx}
\usepackage[utf8]{inputenc}
\usepackage[T1]{fontenc}
\usepackage[colorlinks,linkcolor=blue, citecolor=blue,
urlcolor=blue]{hyperref}

\begin{document}
	\title{Reduced Reservoir Theory for Bose-Einstein Condensates and Vortex Mutual Friction}
	\author{Nils A. Krause}
	\email{krani496@otago.ac.nz}
	\affiliation{Department of Physics, University of Otago, Dunedin, New Zealand}
	\affiliation{Dodd-Walls Centre for Photonic and Quantum Technologies}
	\author{Ashton S. Bradley}
	\affiliation{Department of Physics, University of Otago, Dunedin, New Zealand}
	\affiliation{Dodd-Walls Centre for Photonic and Quantum Technologies}

	\date{\today}
	\begin{abstract}
		Open quantum systems theory of Bose-Einstein condensates describes dynamics of condensate growth, vortex dynamics, and other non-equilibrium processes. However, quantitative tests remain sparse,  motivating a general analytic reduction of reservoir interactions. We develop a stochastic formalism that includes all excitations, including low-energy phonons, in the effective reservoir acting on a reduced set of degrees of freedom. When individual scattering events are fast compared with condensate motion, our variational reduction gives stochastic Euler-Lagrange equations for the condensate's collective coordinates, which captures the effects of scattering from phonons as well as free particles. We apply this formalism to calculate the mutual friction coefficient for vortices in a quasi-two-dimensional condensate, finding that it is about 40\% higher than previous estimates based on high-energy cutoff approximations.
	
	\end{abstract}
	\flushbottom
	\maketitle
	
	\section{Introduction}
	Bose-Einstein condensates \cite{pitaevskii_bose-einstein_nodate} allow the study of diverse non-equilibrium phenomena such as the dynamics of vortices \cite{fetter_vortices_1966,matthews_vortices_1999,abo-shaeer_observation_2001,fetter_vortices_2001,kwon_sound_2021}, solitons \cite{burger_dark_1999,jones_motions_1982} and phase transitions \cite{weiler_spontaneous_2008,goo_defect_2021,goo_universal_2022} under highly controlled conditions. At very low temperatures their evolution can be captured by the Gross-Pitaevskii equation (GPE) \cite{gross_structure_1961,pitaevskii_vortex_1961}. In some cases, knowledge of a small subset of degrees of freedom is sufficient for the description of condensate dynamics and the GPE can be further simplified to only a few characterising parameters. A particular example is the point vortex model (PVM) of vortex motion \cite{schwarz_three-dimensional_1985,schwarz_three-dimensional_1988} that characterizes condensate evolution via the trajectories of vortex positions, allowing to study two dimensional turbulence \cite{gauthier_giant_2019,johnstone_evolution_2019,stockdale_universal_2020,reeves_turbulent_2022}.
	
	However, being fundamentally a zero temperature theory, the GPE can not describe the effect of thermal fluctuations on the condensate dynamics. To account for finite temperature, several numerical approaches have been put forward \cite{popov_functional_1988,griffin_conserving_1996,hutchinson_finite_1997,anglin_cold_1997,stoof_initial_1997,stoof_coherent_1999,zaremba_dynamics_1999,proukakis_finite-temperature_2008,gardiner_number-conserving_2007,billam_second-order_2013}. \cite{davis_dynamics_2001,davis_simulations_2001,davis_simulations_2002} introduced the notion of a projector onto a coherent region of highly occupied states that captures the condensate. This informed the development of the stochastic projected Gross-Pitaevskii equation (SPGPE) \cite{gardiner_stochastic_2002,gardiner_stochastic_2003,blakie_dynamics_2008}. It couples the coherent region to the other states of the system forming the incoherent region that is treated as a static reservoir. The SPGPE has proven successful in the numerical study of vortex nucleation \cite{bradley_bose-einstein_2008}, phase transition dynamics \cite{weiler_spontaneous_2008,liu_dynamical_2018}, Kelvin mode excitations \cite{rooney_suppression_2011} and persistent current formation \cite{rooney_persistent-current_2013}.
	
	Recently, the SPGPE has also been employed as a method for the derivation of analytical results. It has been employed in the calculation of the mutual friction of vortices \cite{mehdi_mutual_2023}, damping rates for Jones-Roberts solitons \cite{krause_thermal_2024,baker-rasooli_observation_2025} and condensate growth in the linear regime \cite{krause_equilibrium_2025}. While efficient in obtaining an order of magnitude estimate, to enable analytical progress, the interaction between condensate and excitations in the coherent region is neglected. Hence, decay rates estimated analytically via the SPGPE formalism are systematically underestimated. This holds true even by choosing the cutoff between coherent and incoherent region artificially low: The SPGPE assumes the particles in the incoherent region to behave essentially as free particles. However, by choosing an excessively low cutoff, part of the incoherent region lies deep in the phonon regime, in which the number of particles in these states is drastically increased. These observations lead to the natural question: can the SPGPE formalism be adapted to enable the efficient estimate of analytical results for the condensate dynamics stemming from interactions with all the excitations?
	
	The current work lines out how to answer this question, establishing a general method for deriving analytical estimates for condensate dynamics starting from first-principles. We consider systems where there is a set of parameters $\boldsymbol{\lambda}$ that is associated with condensate motion. We require these parameters to be only weakly affected by scattering with non condensed particles. At the same time, individual scattering events are to happen on a timescale short compared to the evolution timescale of the parameters. As a particular example we have in mind a configuration of vortices, in which case the parameters $\boldsymbol{\lambda}$ are given by the positions of the vortices. In a certain sense, in standard SPGPE treatment these parameters would instead correspond to the occupation numbers and relative phases of the single particle states.
	
	While relying heavily on standard SPGPE frameworks, the arguments in this work differ in several key aspects in order to adapt for the aim of deriving analytical results. In particular, the choice between system and bath differs greatly.
	
	The first question we hence have to answer is the choice of system. To make use of the SPGPE formalism, the system (that will be called condensate or $C$-region in the following) and the bath (the incoherent or $I$-region) have to be spanned by orthogonal single-particle states that combined form a complete orthonormal set. For the purpose of deriving analytical estimates for condensate dynamics, the choice of the condensate region has to fulfil two criteria
	\begin{itemize}
		\item It has to contain the condensate for the time the equations are evolved.
		\item The condensate region ahould be rather small. In particular, the incoherent region needs to be large enough so that describing it by \emph{all} excitations causes only a minor error.
	\end{itemize}
	In the SPGPE, the first condition is solved by building the coherent region out of a large amount of states so that a large amount of possible condensate configurations can be captured. That is in light of condition two not possible now. To circumvent this requirement we make use of the assumption that we can characterize the condensate by a number of parameters $\boldsymbol{\lambda}$, determining a wavefunction $\psi_{\boldsymbol{\lambda}}$, that under GPE evolution for the condensate at time $t$ takes the value $\boldsymbol{\lambda}_0(t)\in C_0$. The smallest possible choice for the condensate region that captures the GPE condensate state for the full evolution is given by the linear span\footnote{Taking the linear span is required as the condensate region has to be a linear space for the separation in (\ref{decomposition}) to be well defined.} of the GPE states
	\begin{align}
		\mathcal{C}_0=\text{span}\left\{\psi_{\boldsymbol{\lambda}_0}|\boldsymbol{\lambda}_0\in C_0\right\}.
	\end{align}
	This choice would, in very good, approximation, return the GPE. While this is consistent, it does not improve upon the assumptions we already employ. It is to restrictive a choice and does not allow to capture interaction with the bath properly.
	
\begin{figure}
		\centering
		\includegraphics[width=1\linewidth]{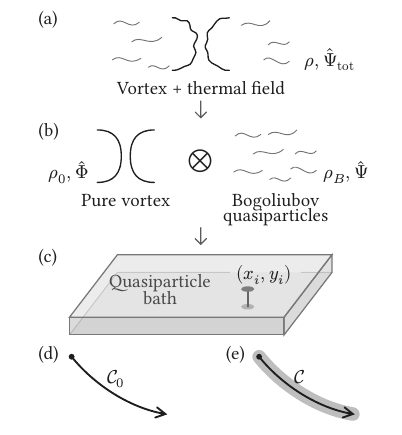}
		\caption{Schematic of the approach in this work, illustrated for a single vortex. (a) The full system can be seen as a vortex with excitations on top. (b) The system is split into an unperturbed vortex and a Bogoliubov bath. (c) The vortex can be characterised by its position $(x_i,y_i)$ and is moving through the bath. (d) Neglecting the bath the vortex (black dot) moves along the GPE trajectory of states in $\mathcal{C}_0$. The condensate region $\mathcal{C}$ encompasses a small environment around this curve represented by the grey region in (e) that contains vortex states stemming from vortices pushed away from $\mathcal{C}_0$ by the interaction with the Bogoliubov bath.}
		\label{fig:span}
	\end{figure}

	To calculate corrections due to the coupling to the bath we have to consider that the bath can push $\boldsymbol{\lambda}$ away from $C_0$. We hence consider an environment around $C_0$
	\begin{align}
		\label{C}
		C=\{\boldsymbol{\lambda}|\ \exists\boldsymbol{\lambda}_0\in C_0:\ |\boldsymbol{\lambda}-\boldsymbol{\lambda}_0|<\delta\}
	\end{align}
	with some small $\delta>0$. We than choose the condensate region as
	\begin{align}
		\label{condensateregion}
		\mathcal{C}=\text{span}\left\{\psi_{\boldsymbol{\lambda}}|\boldsymbol{\lambda}\in C\right\}.
	\end{align}
	This choice of the condensate region is illustrated in figure \ref{fig:span}(e) for the example of a vortex state.
	
	Having clarified the choice of the condensate region, the next question is how to describe the incoherent region. In standard SPGPE treatment, particles in the incoherent region are high-energetic, allowing to treat them as free particles via a semiclassical single-particle Wigner function description. In this work we are dealing with low-energetic excitations, so that such a treatment is not possible. Instead, we restrict ourselves to homogenous systems at sufficiently high condensate occupation to allow for a Bogoliubov treatment.
	
	\begin{table*}
		\begin{tabular}{c|c|c}
			\hline\hline
			& SPGPE & this work \\
			\hline
			& $\text{span}\left\{\psi_j| H\psi_j=E_j\psi_j,\ E_j<\epsilon_\text{cut}\right\}$, single particle eigenfunctions  & $\mathcal{C}=\text{span}\left\{\psi_{\boldsymbol{\lambda}}|\boldsymbol{\lambda}\in C\right\}$, states in an environment \\
			$C$-region & $\psi_j$ of the single particle Hamiltonian $H$ up to a cutoff $\epsilon_\text{cut}$. & around the GPE condensate evolution $\psi_{\boldsymbol{\lambda}_0}$ \\
			& $\text{span}\left\{\psi_j| H\psi_j=E_j\psi_j,\ E_j>\epsilon_\text{cut}\right\}$, single particle eigenfunctions  & \\
			$I$-region & $\psi_j$ above cutoff, treated as free particles via & all Bogoliubov excitations \\
			& semiclassical Wigner-function. & \\
			integral & & \\
			kernel & $\tilde{\varepsilon}(\textbf{k})=16\pi a_\text{s}^2N_\text{cut}/k$ & $\tilde{E}(\textbf{k})=16\pi a_\text{s}^2F(k/2)/k$ \\
			 &  & $\mathcal{P}\psi(\textbf{r})=\sum_j\phi_j(\textbf{r})\int d^3\textbf{r}'\phi_j^*(\textbf{r}')\psi(\textbf{r}')$,\\
			projector & $\mathcal{P}\psi(\textbf{r})=\sum_j\psi_j(\textbf{r})\int d^3\textbf{r}'\psi_j^*(\textbf{r}')\psi(\textbf{r}')$ & with $\{\phi_j\}$ an orthonormal basis of $\mathcal{C}$ \\
			\hline\hline
		\end{tabular}
		\caption{Comparison between standard SPGPE treatment and this work, only considering energy damping.}
		\label{CandI}
	\end{table*}
	Table \ref{CandI} summarizes the choice of $C$-region and $I$-region in the current treatment and standard SPGPE treatment together with further differences.
	
	Having clarified the separation between system and bath, section \ref{analytical} proceeds very similar to SPGPE treatment to derive a stochastic equation for a classical field, equation. In contrast to SPGPE treatment, in this work the classical field can be seen as being essentially only the condensate.
	
\begin{figure}
		\centering
		\includegraphics[width=1\linewidth]{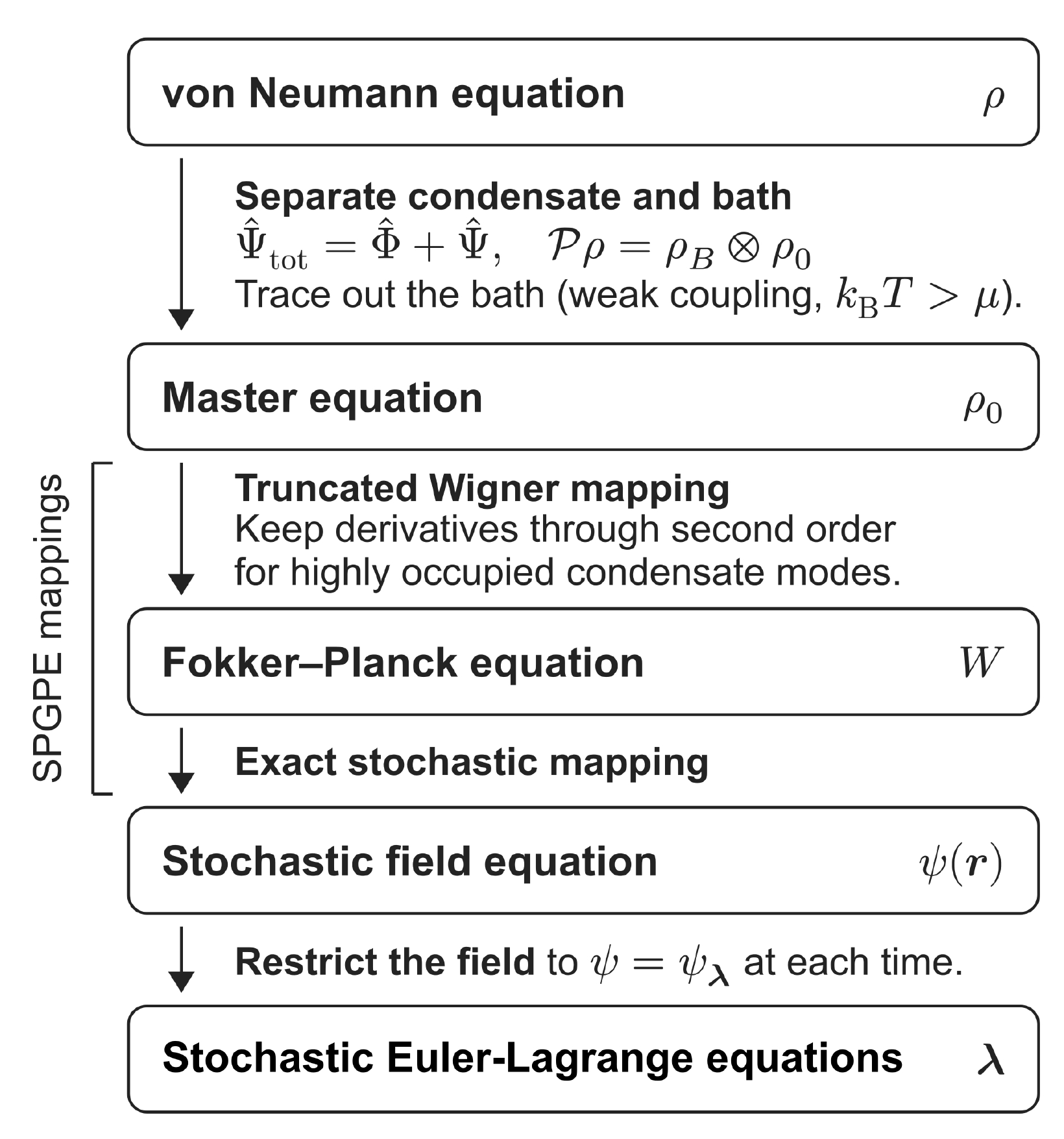}
		\caption{The different steps in the derivation of the equation in this work. In each step assumptions are employed that are outlined next to the arrows and the representation of the condensate changes. We start with the general cold collision Bose gas von Neumann equation (\ref{vonNeumann}) for the full density operator $\rho$. Separating the condensate and excitations and tracing over the latter we obtain the master equation (\ref{master}) for the condensate density operator $\rho_0$. Following SPGPE reasoning we obtain a stochastic equation (\ref{dpsi3D}) in which the condensate is described by a classical field $\psi$. Enforcing that the condensate is characterised by parameters $\boldsymbol{\lambda}$ we finally derive stochastic Euler-Lagrange equations for these parameters (\ref{SELE}).}
		\label{fig:flowchart}
	\end{figure}

	In section \ref{SELEderivation} we make again use of the assumption that the condensate is characterised by the parameters $\boldsymbol{\lambda}$ to derive stochastic Euler-Lagrange equations (SELEs) (\ref{SELE}) for these parameters, the final result of this work. The schematic \ref{fig:flowchart} summarizes the different steps in the derivation together with the approximations employed.
	
	Section \ref{Vortexderivation} demonstrates an application of the derived equation to the mutual friction coefficient for vortices.
	
	\section{Background}
	
	\subsection{Energy Damped SPGPE}
	The SPGPE describes dynamics of a Bose gas at finite temperature by introducing a cutoff energy $\epsilon_\text{cut}$that divides the gas into a low-energetic coherent and high-energetic incoherent region. The incoherent region is treated as a static reservoir and coupled to the coherent region via three distinct mechanisms: energy damping \cite{rooney_stochastic_2012}, number damping \cite{gardiner_stochastic_2002} and evaporative damping \cite{krause_evaporative_2026}. At sufficiently high phase space density, the dominating process has been shown to be energy damping \cite{mehdi_mutual_2023,krause_thermal_2024,krause_equilibrium_2025}.
	
	The energy damped SPGPE in $D$ dimensions can be written as \cite{bradley_low-dimensional_2015}
	\begin{align}
		\label{edSPGPE}
		\begin{split}
			i\hbar (\textbf{S})d\psi(\textbf{r})=&\mathcal{P}\big\{[\mathcal{L}_\text{GP}-\mu]\psi(\textbf{r})dt\\
			&-\hbar\int d^D\textbf{r}'\varepsilon(\textbf{r}-\textbf{r}')\nabla'\cdot \textbf{j}(\textbf{r}')\psi(\textbf{r})dt\\
			&-\hbar\psi dU(\textbf{r})\big\}.
		\end{split}
	\end{align}
	Here, $(\textbf{S})$ denotes that the equation is in Stratonovich form, we introduced the Gross-Pitaevskii operator
	\begin{align}
		\mathcal{L}_\text{GP}=-\frac{\hbar^2}{2m}\Delta\psi(\textbf{r})+g|\psi(\textbf{r})|^2,
	\end{align}
	as well as the current density
	\begin{align}
		\textbf{j}(\textbf{r})=\frac{\hbar}{m}\Im\{\psi^*(\textbf{r})\nabla\psi(\textbf{r})\}
	\end{align}
	and $dU$ is real noise with
	\begin{align}
		\langle dU(\textbf{r})dU(\textbf{r}')\rangle=\frac{2k_BT}{\hbar}\varepsilon(\textbf{r}-\textbf{r}')dt.
	\end{align}
	The integral kernel $\varepsilon$ characterizes the strength of energy damping. In three dimensions we have
	\begin{align}
		\tilde{\varepsilon}_3(\textbf{k})=16\pi a_\text{s}^2N_\text{cut}/k
	\end{align}
	and in two dimensions
	\begin{align}
		\begin{split}
			\tilde{\varepsilon}_2(\textbf{k})&=8N_\text{cut}a_\text{s}^2e^{[kl_z]^2/4}K_0\left(\frac{[k l_z]^2}{4}\right),
		\end{split}
	\end{align}
	where we introduced the modified Bessel function of the second kind $K_0$, the $D$ dimensional Fourier transform
	\begin{align}
		\tilde{f}(\textbf{k})=\int d^D\textbf{r}e^{-i\textbf{k}\cdot\textbf{r}}f(\textbf{r})
	\end{align}
	and the particle number at the cutoff $\epsilon_\text{cut}$
	\begin{align}
		N_\text{cut}=\frac{1}{e^{\beta[\epsilon_\text{cut}-\mu]}-1}.
	\end{align}
	
	\subsection{Vortex core shape}
	We employ the approximation of the vortex density
	\begin{align}
		\label{vortexcore}
		n_\text{v}(\textbf{r})=n(1-2e^{-\Lambda r/\xi}+e^{-2\Lambda r/\xi})
	\end{align}
	as introduced by \cite{bradley_velocity_2025}. $\Lambda=0.8249...$ is chosen to achieve the correct gradient of the wavefunction at the position of the vortex. However, for all purposes of this work the precise value of $\Lambda$ turns out to be of no relevance.
	
	\subsection{Stochastic point vortex model}
	In \cite{mehdi_mutual_2023} it was shown that a system of N unit charge point vortices with positions
	\begin{align}
		\textbf{r}_i=(x_i,y_i,0)
	\end{align}
	evolving according to a GPE containing additional damping and noise terms can be described via a stochastic point vortex model (PVM)
	\begin{align}
		\label{SPVM}
		d\textbf{r}_i=\textbf{v}_idt-\alpha q_i\hat{e}_z\times\textbf{v}_idt+\sqrt{2\eta}d\textbf{w}_i.
	\end{align}
	Here, the local superfluid velocity of the $i$th vortex is
	\begin{align}
		\textbf{v}_i=\frac{\hbar}{m}\sum_{j\neq i}\frac{q_i}{|\textbf{r}_i-\textbf{r}_j|^2}(y_j-y_i,x_i-x_j,0)
	\end{align}
	and its charge $q_i=\pm1$. The damping is determined by the mutual friction coefficient $\alpha$, while the noise terms $d\textbf{w}_i=(d\textbf{w}_{i,x},d\textbf{w}_{i,y},0)$ fulfil
	\begin{align}
		\langle d\textbf{w}_{i,a}d\textbf{w}_{j,b}\rangle=\delta_{ij}\delta_{ab}dt
	\end{align}
	with
	\begin{align}
		\eta=\alpha\frac{k_BT}{2\pi n\hbar}.
	\end{align}
	
	A mutual friction coefficient for the stochastic PVM was derived from the energy damping term of the SPGPE (\ref{edSPGPE}) and can be written as
	\begin{align}
		\label{alphaepsexact}
		\alpha_\varepsilon=\frac{1}{2\pi n_0}\int \frac{d^2\textbf{k}}{(2\pi)^2}\tilde{\varepsilon}_2(\textbf{k})|\widetilde{\partial_x n_\text{v}}(\textbf{k})|^2.
	\end{align}
	This mutual friction coefficient is approximated by noting that $|\widetilde{\partial_x n_\text{v}}(\textbf{k})|^2$ peaks at $k=1/\xi$ while $\tilde{\varepsilon}_2$ is relatively flat and using a Gaussian core for the vortex density $n_\text{v}$ to give
	\begin{align}
		\label{alphaeps}
		\alpha_\varepsilon\simeq\frac{n\tilde{\varepsilon}_2(1/\xi)}{4}.
	\end{align}
	The coefficient has been found to be somewhat smaller than previous estimates \cite{fedichev_dissipative_1999} and to agree in order of magnitude with Zaremba-Nikuni-Griffin simulations \cite{jackson_finite-temperature_2009}. In particular, it was found to be $20-30\%$ smaller than experimental measurements of mutual friction \cite{moon_thermal_2015}.
	
	The use of the energy damped SPGPE in deriving the estimate implies not only the neglect of number damping, which is readily justified being much weaker than energy damping. It also means an introduction of an energy cutoff, so that decay due to scattering with sound waves is not accounted for in the analytical estimate\footnote{More precisely any scattering of the vortices with thermal excitations below the cutoff are neglected.}. The neglect of this additional decay channel is partially accounted for in the work by choosing an excessively low cutoff, effectively treating the sound waves as free particles. In the main part we present an analytical result for $\alpha$ including also the sound waves derived by a treatment inspired by the SPGPE formalism but allowing for an explicit inclusion of all Bogoliubov excitations. It also avoids the need for fixing an energy cutoff, enabling truly first principle estimates without any free parameters.
	
	\section{Derivation of the Reservoir theory}
	\label{analytical}
	We consider a system that can be described by the Hamiltonian
	\begin{align}
		\label{Htot}
		\begin{split}
			\hat{H}_\text{tot}&=\int d^3\textbf{r}\hat{\Psi}_\text{tot}^\dagger(\textbf{r})H\hat{\Psi}_\text{tot}(\textbf{r})+\hat{H}_{I},\\
			\hat{H}_{I}&=\frac{g}{2}\int d^3\textbf{r}\hat{\Psi}_\text{tot}^\dagger(\textbf{r})\hat{\Psi}_\text{tot}^\dagger(\textbf{r})\hat{\Psi}_\text{tot}(\textbf{r})\hat{\Psi}_\text{tot}(\textbf{r}),\\ H&=-\frac{\hbar^2}{2m}\Delta+V(\textbf{r})
		\end{split}
	\end{align}
	with the s-wave coupling strength
	\begin{align}
		g=\frac{4\pi\hbar^2a_\text{s}}{m}.
	\end{align}
	We decompose the total field operator $\hat{\Psi}_\text{tot}$ into a field operator that essentially contains the condensate state $\hat{\Phi}$\footnote{The precise choice of $\hat{\Phi}$ is not strictly relevant for most of the argumentation, as long as it only contains 'a few' states next to the condensate. In this work we choose those states to be given by $\mathcal{C}$ (see (\ref{condensateregion})).} (e.g. the vortex configuration) and a bath field operator $\hat{\Psi}$
	\begin{align}
		\label{decomposition}
		\hat{\Psi}_\text{tot}=\hat{\Phi}+\hat{\Psi}.
	\end{align}
	
	We are interested in the dynamics of the condensate. We argue analogously to the derivation of the SPGPE \cite{gardiner_stochastic_2002,gardiner_stochastic_2003}, the central difference being the choice of system and bath: in the SPGPE a rather large number of states is chosen to evolve dynamically, allowing for the study of a wide variety of physics without strong assumptions. In this work, the system is chosen to be close to containing only the condensate state, while the bath is a rather large region containing all other states. This requires rigid assumptions about the system, but allows for analytical tractability.
	
	We can separate the total Hamiltonian (\ref{Htot}) into a condensate Hamiltonian $H_0$, a bath Hamiltonian $H_B$ and an interaction Hamiltonian $H_I$ as outlined in appendix \ref{Hseparation}. Introducing the superoperators
	\begin{align}
		\mathcal{L}_j\cdot=-\frac{i}{\hbar}[\hat{H}_j,\cdot]
	\end{align}
	the full system evolves according to the von Neumann equation
	\begin{align}
		\label{vonNeumann}
		\dot{\rho}=(\mathcal{L}_B+\mathcal{L}_0+\mathcal{L}_I)\rho.
	\end{align}
	
	We continue analogous as for SPGPE. We assume weak coupling between the condensate and the bath. In particular, we will assume
	\begin{itemize}
		\item Only terms up to quadratic order in the interaction term $\mathcal{L}_I$ need to be kept in the evolution. All higher orders are negligible.
		\item Coherences between bath and condensate are small or spatially separated\footnote{Vortices, for example, move slower than the speed of sound. Information in the bath, however, travels at the speed of sound, leading to a rapid spatial separation.} so that they average out on the relevant time scales and can be seen as a higher order correction.
		\item  The bath $\rho_B$ stays in equilibrium throughout. In particular, the influence of excitations in the condensate on the bath can be neglected.
	\end{itemize}
	We make one additional approximation:
	\begin{itemize}
		\item The coupling between the condensate region and the bath is dominated by number conserving scattering events.
	\end{itemize}
	This approximation allows to neglect several terms, greatly simplifying the equations. For instance, we can drop all the terms with an unequal number of $\hat{\Phi}$, $\hat{\Phi}^	\dagger$ in the interaction Hamiltonian (\ref{HI}). It is informed by the dominance of the number conserving energy damping in the SPGPE at high phase space density \cite{mehdi_mutual_2023,krause_thermal_2024,krause_equilibrium_2025,krause_evaporative_2026}. Note that considering interactions between bath particles introduces another non number conserving decay channel, anomalous energy damping, not present in standard SPGPE treatment. This process is also neglected in the main part and lined out in appendix \ref{AnomalousEnergDamping}.
	
	Analogue to SPGPE treatment, we introduce next to the full density operator $\rho$ the reduced density operator
	\begin{align}
		\rho_0=\text{Tr}_B(\rho)
	\end{align}
	and the bath density operator
	\begin{align}
		\rho_B=\text{Tr}_0(\rho).
	\end{align}
	We further introduce a projector $\mathcal{P}$ on the space of density operators by
	\begin{align}
		\mathcal{P}\rho=\rho_B\otimes\text{Tr}_B\{\rho\}\equiv v
	\end{align}
	and more generally
	\begin{align}
		\mathcal{P}\hat{A}=\rho_B\otimes\text{Tr}_B\{\hat{A}\},
	\end{align}
	as well as $\mathcal{Q}=1-\mathcal{P}$.
	 
	Continuing to follow the SPGPE reasoning as outlined in appendix \ref{vderivation} we find the equation for $v$
	\begin{align}
		\label{veq}
		\begin{split}
			\dot{v}&=(\mathcal{L}_B+\mathcal{L}_0)v\\
			&+\left\{\mathcal{P}\mathcal{L}_I\int_0^td\tau\exp[(\mathcal{L}_B+\mathcal{L}_0)\tau]\mathcal{Q}\mathcal{L}_I\right\}v(t).
		\end{split}
	\end{align}
	If $\rho_B$ is close to thermal equilibrium we have $\mathcal{L}_Bv\simeq0$.
	
	To obtain a closed equation for the condensate subsystem we now take the partial trace over the bath of (\ref{veq}). The first line gives a unitary evolution with the Hamiltonian (\ref{H0})
	\begin{align}
		\begin{split}
			\hat{H}_0&\simeq\int d^3\textbf{r}\hat{\Phi}^\dagger(\textbf{r})[H-\mu]\hat{\Phi}(\textbf{r})\\
			&+\frac{g}{2}\int d^3\textbf{r}\hat{\Phi}^\dagger(\textbf{r})\hat{\Phi}^\dagger(\textbf{r})\hat{\Phi}(\textbf{r})\hat{\Phi}(\textbf{r}).
		\end{split}
	\end{align}
	
	The second line of (\ref{veq}) accounts for the coupling to the incoherent region, as outlined in appendix \ref{coupling}, that is determined by autocorrelations of the bath field operator $\hat{\Psi}$.
	
	\subsection{Bogoliubov regime}
	So far, the argumentation is in principal valid for any bath in equilibrium. We now make several assumptions about the bath Hamiltonian $\hat{H}_B$ and the bath region in order to fix autocorrelations of the bath field operator $\hat{\Psi}$. We assume that
	\begin{itemize}
		\item the system is homogenous $H=-\hbar^2\Delta/2m$.
		\item in the bath Hamiltonian $\hat{H}_B$ the condensate density and anomalous density can be approximated by the chemical potential $n_0(\textbf{r})g\simeq\tilde{m}_0(\textbf{r})g\simeq\mu$.
		\item the scattering  between bath particles described by the third line in (\ref{HB}) can be neglected.
		\item we can approximately treat the bath as containing all states with nonzero momentum.
	\end{itemize}
	Based on these assumptions, we approximate the time evolved bath operator as a Bogoliubov bath
	\begin{align}
		\label{bathoperator}
		\begin{split}
			\hat{\Psi}(\textbf{r},\tau)&\simeq\sum_{\textbf{k}\neq0}\frac{e^{i\textbf{k}\cdot\textbf{r}}}{\sqrt{L^3}}\left(u_\textbf{k}\hat{\alpha}_\textbf{k}e^{i\omega_\textbf{k}\tau}+v_{-\textbf{k}}\hat{\alpha}^\dagger_{-\textbf{k}}e^{-i\omega_\textbf{k}\tau}\right)
		\end{split}
	\end{align}
	with the volume $L^3$, the Bogoliubov dispersion
	\begin{align}
		\omega_k=\frac{k}{\sqrt{2m}}\sqrt{2\mu+\frac{\hbar^2k^2}{2m}}
	\end{align}
	and amplitudes
	\begin{align}
		u_k,v_k=\pm\left(\frac{E_k}{2\hbar\omega_k}\pm\frac{1}{2}\right)^{1/2}.
	\end{align}
	We also introduced the free particle energy
	\begin{align}
		E_k=\mu+\frac{\hbar^2 k^2}{2m}.
	\end{align}
	
	Strictly, the decomposition (\ref{decomposition}) with this choice of the bath is only valid if the system operator $\hat{\Phi}$ consists only of the lowest possible condensate state $\hat{a}_0$. We make these assumptions anyway, expecting the error terms due to an inappropriate choice of the bath to be small as long as the condensate excitation is small and $\hat{\Phi}$ is made up of only 'a few' states in its proximity.
	
	The autocorrelations of the bath field operator $\hat{\Psi}$ that are needed in characterising the coupling to the bath are listed in appendix \ref{Autocorrelations} and used in appendix \ref{commutatorsevaluation} to evaluate this coupling.
	
	Defining the scattering rate
	\begin{align}
		\label{M}
		\begin{split}
			&M(\textbf{v},\hat{\omega})=\frac{8\hbar^2a_\text{s}^2}{(2\pi)^3m^2}\int d^3\textbf{k}\int d^3\textbf{k}'e^{i[\textbf{k}-\textbf{k}']\cdot\textbf{v}}\\
			&\times[(|u_\textbf{k}|^2|u_{\textbf{k}'}|^2+u_\textbf{k}v_\textbf{k}u_{\textbf{k}'}v_{\textbf{k}'})F(\textbf{k})\{F(\textbf{k}')+1\}\\
			&\times\delta(\hat{\omega}-\omega_\textbf{k}+\omega_{\textbf{k}'})\\
			&+(|u_\textbf{k}|^2|v_{\textbf{k}'}|^2+u_\textbf{k}v_\textbf{k}u_{\textbf{k}'}v_{\textbf{k}'})F(\textbf{k})F(\textbf{k}')\\
			&\times\delta(\hat{\omega}-\omega_\textbf{k}-\omega_{\textbf{k}'})\\
			&+(|v_\textbf{k}|^2|u_{\textbf{k}'}|^2+u_\textbf{k}v_\textbf{k}u_{\textbf{k}'}v_{\textbf{k}'})\{F(\textbf{k})+1\}\{F(\textbf{k}')+1\}\\
			&\times\delta(\hat{\omega}+\omega_\textbf{k}+\omega_{\textbf{k}'})\\
			&+(|v_\textbf{k}|^2|v_{\textbf{k}'}|^2+u_\textbf{k}v_\textbf{k}u_{\textbf{k}'}v_{\textbf{k}'})\{F(\textbf{k})+1\}F(\textbf{k}')\\
			&\times\delta(\hat{\omega}+\omega_\textbf{k}-\omega_{\textbf{k}'})]
		\end{split}
	\end{align}
	with
	\begin{align}
		F(\textbf{k})\equiv\langle\alpha_\textbf{k}^\dagger\alpha_\textbf{k}\rangle=\frac{1}{e^{\beta\hbar\omega_\textbf{k}}-1}
	\end{align}
	we find the master equation
	\begin{align}
		\label{master}
		\begin{split}
			\dot{\rho}_0&=\mathcal{L}_0\rho_0\\
			&-\int d^3\textbf{r}_1\int d^3\textbf{r}_2\big([U(\textbf{r}_1),M(\textbf{v},-\mathcal{L}_0/i)U(\textbf{r}_2)\rho_0]\\
			&+[\rho_0M(\textbf{v},\mathcal{L}_0/i)U(\textbf{r}_2),U(\textbf{r}_1)]\big).
		\end{split}
	\end{align}
	
	We can still argue analogously to the energy damping case in the SPGPE. Noting
	\begin{align}
		F(\textbf{k})+1=e^{\beta\hbar\omega_k}F(\textbf{k})
	\end{align}
	 we conclude via renaming $\textbf{k}\leftrightarrow\textbf{k}'$ (and the symmetry under $\textbf{k},\textbf{k}'\rightarrow-\textbf{k},-\textbf{k}'$)
	\begin{align}
		M(\textbf{v},\omega)=e^{-\beta\hbar\omega}M(\textbf{v},-\omega).
	\end{align}
	Assuming the scattering to be close to elastic with the energy exchange of a single scattering event small against the temperature $\hbar\omega\ll k_\text{B}T$ we arrive at
	\begin{align}
		\label{Momega}
		M(\textbf{v},\omega)\simeq M(\textbf{v},0)-\frac{\beta\hbar\omega}{2}M(\textbf{v},0).
	\end{align}
	Besides neglecting the anomalous energy damping outlined in appendix \ref{AnomalousEnergDamping}, this is the only point at which we evoke a constraint on the lower bound for the temperature. Hence, we can expect the treatment presented here to still hold at lower temperatures at which SPGPE treatment that requires $\mu\ll k_BT$ fails.
	
	In deriving the damping and noise term we can now proceed line to line identically to the derivation of energy damping. There are only two differences: the meaning of the projector and the elastic scattering rate $M(\textbf{v},0)$.
	
	The calculation of the elastic scattering rate in appendix \ref{ElasticScatteringRate} leads to the introduction of the integral kernel
	\begin{align}
		\label{E}
		\begin{split}
			E(v)=16\pi a_\text{s}^2\int\frac{d^3\textbf{k}}{(2\pi)^3}e^{i\textbf{k}\cdot\textbf{v}}\frac{F(k/2)}{k}
		\end{split}
	\end{align}
	with which we can write the master equation (\ref{master}) using (\ref{Momega}) as
	\begin{align}
		\label{masterhighT}
		\begin{split}
			\dot{\rho}_0&=\mathcal{L}_0\rho_0-\int d^3\textbf{u}\int d^3\textbf{v}E(\textbf{v})\\
			&\times\bigg(\frac{k_BT}{\hbar}[U(\textbf{u}+\textbf{v}/2),[U(\textbf{u}-\textbf{v}/2),\rho_0]]\\
			&-\frac{1}{2\hbar}[U(\textbf{u}+\textbf{v}/2),\{[\hat{H}_0,U(\textbf{u}-\textbf{v}/2)],\rho_0\}]\bigg).
		\end{split}
	\end{align}
	
	The master equation (\ref{masterhighT}) can then be mapped via a Wigner mapping to a Fokker-Planck equation from which a stochastic equation can be derived. We do not explicitly show this procedure here, it can be translated line to line from SPGPE treatment of the energy damping \cite{gardiner_stochastic_2003}, with the only differences being the integral kernel $E$ instead of $\varepsilon$ and the states encompassed by the coherent and condensate region, respectively\footnote{Technically in the SPGPE the same states can be chosen to lie in the coherent/condensate region as in the treatment presented in this work. The assumptions to derive the equation of form (\ref{masterhighT}) require a different choice, the mapping to the Fokker-Planck equation and from there to the stochastic equation can, however, be performed identically independent of the choice of states, with the difference in the result lying in the projector.}.
			
	We hence have an equation for the condensate region
	\begin{align}
		\label{dpsi3D}
		\begin{split}
			i\hbar (\textbf{S})d\psi(\textbf{r})=&\mathcal{P}\bigg\{[\mathcal{L}_\text{GP}-\mu]\psi(\textbf{r})dt\\
			&-\hbar\int d^3\textbf{r}'E(\textbf{r}-\textbf{r}')\nabla'\cdot \textbf{j}(\textbf{r}')\psi(\textbf{r})dt\\
			&-\hbar\psi dU(\textbf{r})\bigg\}.
		\end{split}
	\end{align}
	Here, $dU$ is real noise with
	\begin{align}
		\langle dU(\textbf{r})dU(\textbf{r}')\rangle=\frac{2k_BT}{\hbar}E(\textbf{r}-\textbf{r}')dt.
	\end{align}
	
	Note, however, the meaning of the projector $\mathcal{P}$ and the c-field $\psi$ here differs vastly. In the SPGPE the projector projects onto low energetic eigenstates of the single particle Hamiltonian and $\psi$ describes particles occupying all these states. In this work, $\psi$ is supposed to describe only a small region around the condensate.
	
	\subsection{Timescales}
	\label{timescales}
	
\begin{figure}
		\centering
		\includegraphics[width=1\linewidth]{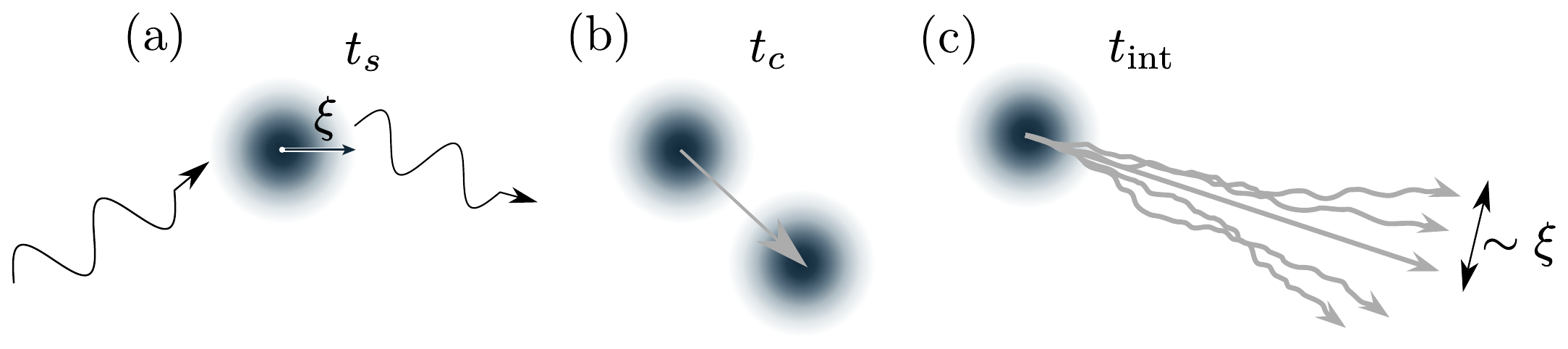}
		\caption{Schematic representation of the relevant timescales in the description: (a) the timescale $t_s$ on which a single excitation scatters on the condensate (for a vortex, the time a phonon takes to trespass the vortex core), (b) the timescale $t_c$ on which the condensate evolves (for a vortex, the time it takes to move by a healing length) and (c) the timescale $t_\text{int}$ on which the coupling to the bath induces a difference on the scale of the condensate (for a vortex a difference in position on the order of a healing length).}
		\label{fig:timescales}
	\end{figure}

	$\delta$ introduced in (\ref{C}) determines how far we allow the parameters $\boldsymbol{\lambda}$ to deviate from the GPE trajectory $C_0$. So far, we have not commented much on its choice in this work. It comes down to the two requirements we outlined for the condensate region:
	\begin{itemize}
		\item On the one hand, it has to be large enough so that the actual condensate is captured by the condensate region throughout the evolution.
		\item On the other hand, it has to be small enough so that the orthogonal space to $\mathcal{C}$ can be approximated by all Bogoliubov excitations.
	\end{itemize}
	We resolve this tension by considering the timescales of the system. We have the following
	\begin{itemize}
		\item the time of a scattering event between a bath particle and the condensate is given by the timescale $t_s$. For example, for the evolution of a vortex, this is the time a phonon, travelling with the speed of sound $c$, needs to pass through the vortex, whose extension is on the scale of the healing length. Hence, for vortex motion $t_s\sim\hbar/\mu$. 
		\item $\boldsymbol{\lambda}$ changes on the condensate timescale $t_c$.
		\item The timescale on which a noticeable change of $\boldsymbol{\lambda}$ accumulates due to the coupling to the bath is $t_\text{int}$.
	\end{itemize}
	The timescales are schematically represented in figure \ref{fig:timescales}. Typically we can assume
	\begin{align}
		t_s\ll t_c\ll t_\text{int}.
	\end{align}

	Limiting the time we evolve to $t_\text{max}\ll t_\text{int}$ we can choose $\delta$ rather small without violating the first condition, thereby fulfilling the second condition. After $t_\text{max}$ we assume that the initial parameters $\boldsymbol{\lambda}_0(0)$ evolved into a classical mixture of parameters $\{\boldsymbol{\lambda}\}$\footnote{Basically we assume that the condensate state is not a superposition, but of the form $\psi_{\boldsymbol{\lambda}}$ with some $\boldsymbol{\lambda}\in \mathcal{C}$. A very reasonable assumption in many cases, for example for vortex configurations that will keep their singularities.}. This assumption, in combination with a Markov assumption, allows us to evolve each of the parameter sets in $\{\boldsymbol{\lambda}\}$ individually, using equation (\ref{dpsi3D}).
	
	On the timescale $t_\text{int}$, such a procedure effectively changes the meaning of the projector $\mathcal{P}$ in equation (\ref{dpsi3D}). It now projects solely onto states that correspond to a particular parameter set $\boldsymbol{\lambda}$, superpositions of these states are now forbidden. This is in accordance with the initial assumptions and the exact condition imposed onto the GPE in the Lagrangian treatment in the following section \ref{SELEderivation}.
	
	\if
	If we only evolve for a time $T$ that is small compared to the timescale on which the coupling to the incoherent region affects the condensate, we can assume that the condensate can be expressed as
	\begin{align}
		\psi(t)\simeq e^{i\theta}\psi_{\boldsymbol{\lambda}_0}+\delta\boldsymbol{\lambda}\cdot\nabla_{\boldsymbol{\lambda}}\psi_{\boldsymbol{\lambda}}|_{\boldsymbol{\lambda}=\boldsymbol{\lambda}_0}
	\end{align}
	with some small $|\delta\boldsymbol{\lambda}|\ll1$.
	\fi

	\subsection{Dimensional reduction}
	
	Before we continue the derivation we note that we are interested in applying the developed theory to two dimensional excitations, in particular vortices. To do so will require to reduce one dimension. We do this analogously to the dimensional reduction for the SPGPE derived in \cite{bradley_low-dimensional_2015}, namely assuming that the condensate state is in the single particle ground state along the $z$-direction with oscillator length $l_z$
	\begin{align}
		\phi_0(z)=\frac{1}{(\pi l_z^2)^{1/4}}e^{-z^2/(2l_z^2)}.
	\end{align}
	Replacing $\psi(\textbf{r})\rightarrow\psi(\textbf{r})\phi_0(z)$, where $\psi$ is now the two-dimensional condensate wavefunction, we find
	\begin{align}
		\label{2Dcondensateevolution}
		\begin{split}
			i\hbar (\textbf{S})d\psi(\textbf{r})=&\mathcal{P}\bigg\{[\mathcal{L}_\text{GP}-\mu]\psi(\textbf{r})dt\\
			&-\hbar\int d^2\textbf{r}'E_2(\textbf{r}-\textbf{r}')\nabla'\cdot \textbf{j}(\textbf{r}')\psi(\textbf{r})dt\\
			&-\hbar\psi dU(\textbf{r})\bigg\}.
		\end{split}
	\end{align}
	We introduced the 2D integral kernel
	\begin{align}
		\begin{split}
			E_2(v)&=8a_\text{s}^2\int\frac{d^2\textbf{k}}{(2\pi)^2}e^{i\textbf{k}\cdot\textbf{v}}\\
			&\times\int du\frac{e^{-u^2/2}}{\sqrt{u^2+[\textbf{k}l_z]^2}}F\left(\frac{\sqrt{u^2+[\textbf{k}l_z]^2}}{2l_z}\right).
		\end{split}
	\end{align}
	
	\section{Perturbed Euler-Lagrange equation}
	\label{SELEderivation}
	Consider a $D$-dimensional Gross-Pitaevskii equation with additional noise and damping terms of the form
	\begin{align}
		i\hbar(\textbf{S})d\psi=(\mathcal{L}_\text{GP}-\mu)\psi dt+\mathcal{U}\psi dt.
	\end{align}
	We introduce the GPE Lagrangian
	\begin{align}
		\label{LGP}
		\begin{split}
			L_\text{GP}&=\int d^D\textbf{r}\bigg[\frac{i\hbar}{2}\left(\psi^*\partial_t\psi-\psi\partial_t\psi^*\right)\\
			&-\left(\frac{\hbar^2}{2m}|\nabla\psi|^2+\frac{g}{2}|\psi|^4\right)\bigg].
		\end{split}
	\end{align}
	Assuming that $\psi$ can be fully characterised by the parameters $\boldsymbol{\lambda}$ we have following a variational approach \cite{anderson_variational_1983,kivshar_lagrangian_1995,ankiewicz_dissipative_2007} the system of stochastic Euler-Lagrange equations (SELEs)\footnote{If need be, the Gross-Pitaevskii Lagragian (\ref{LGP}) has first to be re-normalised, as is the case for the dark soliton \cite{kivshar_lagrangian_1995}.}
	\begin{align}
		\label{SELEs}
		\begin{split}
			(\textbf{S})\frac{\partial L_\text{GP}}{\partial\boldsymbol{\lambda}}dt-\frac{d}{dt}\frac{\partial L_\text{GP}}{\partial \partial_t\boldsymbol{\lambda}}dt&=2\int d^D\textbf{r}\Re\left\{[\mathcal{U}\psi]^*\frac{\partial\psi}{\partial \boldsymbol{\lambda}}\right\}dt.\\
		\end{split}
	\end{align}
	Note that $\mathcal{U}\psi$ includes noise terms that are carried along with the rules of standard calculus in the Stratonovoich interpretation.
	
	Since the assumption of characterising parameters is identical to the effective action of the projector as outlined in section \ref{timescales}, we can employ the SELEs for describing the evolution (\ref{dpsi3D}). We are hence interested in
	\begin{align}
	\mathcal{U}\psi dt=\mathcal{U}_\text{diss}\psi dt-\hbar\psi dU(\textbf{r})
	\end{align}
	with the dissipative term
	\begin{align}
		\begin{split}
			\mathcal{U}_\text{diss}\psi dt&=-\hbar\int d^D\textbf{r}'E(\textbf{r}-\textbf{r}')\nabla'\cdot \textbf{j}(\textbf{r}')\psi(\textbf{r})dt\\
			&\simeq\hbar\int d^D\textbf{r}'E(\textbf{r}-\textbf{r}')\partial_tn(\textbf{r}')\psi(\textbf{r})dt\\
			&=\hbar\partial_t\boldsymbol{\lambda}\cdot\int d^D\textbf{r}'E(\textbf{r}-\textbf{r}')\frac{\partial n(\textbf{r}')}{\partial\boldsymbol{\lambda}}\psi(\textbf{r})dt.
		\end{split}
	\end{align}
	
	For the noise term we can write
	\begin{align}
		\begin{split}
		\sqrt{2k_\text{B}T\hbar}d\textbf{W}&\equiv 2\int d^D\textbf{r}\Re\left\{[-\hbar\psi dU(\textbf{r})]^*\frac{\partial\psi}{\partial \boldsymbol{\lambda}}\right\}dt\\
		&=-\hbar\int d^D\textbf{r}\frac{\partial n(\textbf{r})}{\partial\boldsymbol{\lambda}}dU(\textbf{r}).
	\end{split}
	\end{align}
	The components of the noise vector $d\textbf{W}$ fulfil
	\begin{align}
		\langle dW_idW_j\rangle=\int d^D\textbf{r}\int d^D\textbf{r}'E(\textbf{r}-\textbf{r}')\frac{\partial n(\textbf{r})}{\partial\lambda_i}\frac{\partial n(\textbf{r}')}{\partial\lambda_j}dt.
	\end{align}
	Note that for certain classes of the characterising parameters the noise vector turns additive. This is the case if the density can be written as only up to linear order in $\boldsymbol{\lambda}$, such as small excitations on top of a static condensate density. This is also the case if the characterising parameters are given by a position, as the derivatives with regard to the parameters can then be turned into spatial derivatives and the symmetry of $E$ guarantees invariance of the integral under translation. In particular, the evolution of vortex positions will hence emerge as additive.
	
	Thus, we can write the SELEs, the central result of this work
	\begin{align}
		\label{SELE}
		\begin{split}
		&(\textbf{S})\frac{\partial L_\text{GP}}{\partial\boldsymbol{\lambda}}dt-\frac{d}{dt}\frac{\partial L_\text{GP}}{\partial \partial_t\boldsymbol{\lambda}}dt\\
		&=\hbar\int d^D\textbf{r}\int d^D\textbf{r}'E(\textbf{r}-\textbf{r}')\left[\partial_t\boldsymbol{\lambda}\cdot\frac{\partial n(\textbf{r}')}{\partial\boldsymbol{\lambda}}\right]\frac{\partial n(\textbf{r})}{\partial\boldsymbol{\lambda}}dt\\
		&+\sqrt{2k_\text{B}T\hbar}d\textbf{W}.
		\end{split}
	\end{align}
	
	Given a condensate that can be characterised by time dependent parameters $\boldsymbol{\lambda}$ throughout its evolution, equation (\ref{SELE}) determines the evolution of the parameters due to the coupling to non condensed atoms.
	
	\section{An application: Mutual friction of vortices}
	\label{Vortexderivation}
	In this section we apply the SELEs (\ref{SELE}) to calculate the mutual friction coefficient. We assume a system of $N$ well separated vortices with charges $q_j\in\{-1,+1\}$ so that the parameters characterising this system are given by the vortex positions $\boldsymbol{\lambda}=(\textbf{r}_1,...,\textbf{r}_N),\ \textbf{r}_j=(x_j,y_j)$. The Gross-Pitaevskii Lagrangian can be approximated by the point vortex Lagrangian \cite{lucas_sound-induced_2014,mehdi_mutual_2023}
	\begin{align}
		\begin{split}
			L_\text{GP}&\simeq L_\text{PV}=2\pi n\hbar\bigg(\displaystyle\sum_j\frac{q_j}{2}[\partial_tx_jy_j-x_j\partial_ty_j]\\
			&+\frac{\hbar}{m}\displaystyle\sum_{j\neq l}q_jq_l\ln|\textbf{r}_j-\textbf{r}_l|\bigg).
		\end{split}
	\end{align}
	We hence have for the left hand side of the system of SELEs (\ref{SELEs})
	\begin{align}
		\begin{split}
			&\frac{\partial L_\text{GP}}{\partial \textbf{r}_j}-\frac{d}{dt}\frac{\partial L_\text{GP}}{\partial \partial_t\textbf{r}_j}\\
			&=2\pi n_0\hbar\left(q_j\partial_t(-y_j,x_j)+\frac{\hbar}{m}q_j\sum_{l\neq j}q_l\frac{\textbf{r}_j-\textbf{r}_l}{|\textbf{r}_j-\textbf{r}_l|^2}\right).
		\end{split}
	\end{align}
	
	For the right hand side of (\ref{SELE}) we calculate for the dissipative part (see appendix \ref{mutualfrictioncalculations})
	\begin{align}
		\label{Vortexdamping}
		\mathcal{U}_\text{diss}\psi\simeq\frac{13}{36}\pi n^2_0\hbar\tilde{E}_2(1/\xi)\partial_t\textbf{r}_j.
	\end{align}
	We hence have in lowest order of the damping the stochastic PVM (\ref{SPVM}) with mutual friction coefficient
	\begin{align}
		\label{alphaE}
		\alpha_E=\frac{13}{72}n_0\tilde{E}_2(1/\xi).
	\end{align}
	
	We can approximate the mutual friction coefficient (\ref{alphaE}) by the SPGPE kernel $\varepsilon_2$ (see appendix \ref{mutualfrictioncalculations})
	\begin{align}
		\label{alphaEapprox}
		\alpha_E\simeq\frac{13}{9\sqrt{17}}n_0\tilde{\varepsilon}_2(1/\xi)
	\end{align}
	allowing for a direct comparison with the coefficient (\ref{alphaeps}) as estimated in \cite{mehdi_mutual_2023}. The inclusion of the sound waves (under the use of the more precise vortex core ansatz (\ref{vortexcore})) increases the damping by a factor of
	\begin{align}
		\label{comparison}
		\frac{\alpha_E}{\alpha_\varepsilon}\simeq\frac{52}{9\sqrt{17}}\simeq1.401.
	\end{align}
	The Mehdi et al. result (\ref{alphaeps}) predicts $20\%-30\%$ smaller damping than observed experimentally by Moon et al. \cite{moon_thermal_2015}. Hence, the result (\ref{alphaE}) is in excellent agreement with the experiment, claiming $2\%$ smaller to $12\%$ larger damping than observed.
	
\begin{figure}
		\centering
		\includegraphics[width=1\linewidth]{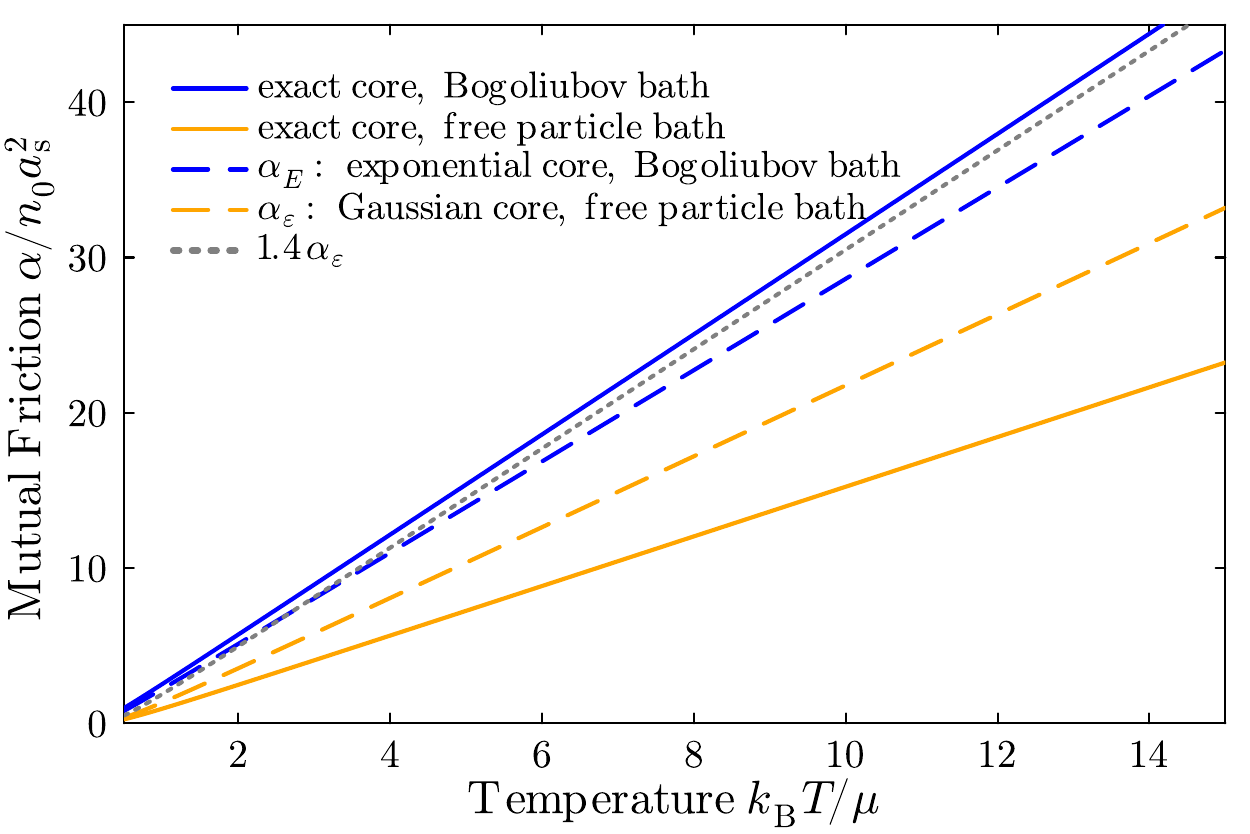}
		\caption{Comparison between the Bogoliubov bath mutual friction coefficient proposed in this work $\alpha_E$ (blue) and the high energy thermal reservoir treatment $\alpha_\varepsilon$ proposed by Mehdi et al. in \cite{mehdi_mutual_2023} (orange, the cutoff choice in their work and this figure is $\epsilon_\text{cut}=2\mu$) for a transverse thickness of the atomic cloud $l_z=2\xi$. The solid lines are calculated from (\ref{alphaEexact}) and (\ref{alphaepsexact}) using the numerically exact vortex core profile, while the dashed lines correspond to the approximations (\ref{alphaE}) and (\ref{alphaeps}) using an exponential and a Gaussian approximation for the vortex core, respectively. The grey dotted line is the approximation (\ref{alphaEapprox}) of the mutual friction derived in this work $\alpha_E\simeq1.4\alpha_\varepsilon$ used for comparison with the Mehdi et al. result $\alpha_\varepsilon$ in (\ref{comparison}). The inclusion of Bogoliubov phonons in this work suggests to increase the mutual friction at $k_BT\gg\mu$ by a factor of 2 for numerical exact core treatment. The approximation employing a Gaussian core in \cite{mehdi_mutual_2023} artificially increases the mutual friction, so that the overall increase suggested here is only $\sim40\%$.}
		\label{fig:alphas}
	\end{figure}

	Figure \ref{fig:alphas} compares the mutual friction coefficient for a Bogoliubov bath derived in this work $\alpha_E$ and the high energy thermal reservoir result $\alpha_\varepsilon$ from \cite{mehdi_mutual_2023}. In our numerically exact treatment of the vortex core profile, the inclusion of Bogoliubov phonons roughly doubles the mutual friction at higher temperature $k_BT\gg\mu$.

	\section{Conclusions}
	This work establishes an analytically tractable fully first-principle method for calculating the thermally induced dynamical evolution of a Bose-Einstein condensate characterised by a collection of parametrised reduced degrees of freedom. The central result is an equation of motion for these parameters (\ref{SELE}) in the form of an Euler-Lagrange equation with additional terms accounting for damping and noise due to thermal fluctuations.
	
We demonstrate the value of the reduced stochstic reservoir theory by application to a condensate containing vortices subject to mutual friction through their interaction with a thermal bath of quasiparticle excitations. The reduced degrees of freedom are the positions of the vortices, and the Euler-Lagrange equation takes the form of a stochastic point vortex model. We find excellent agreement with experimental measurements of mutual friction in BECs \cite{moon_thermal_2015}, improving upon previous analytical estimates based on the standard SPGPE \cite{mehdi_mutual_2023} that could not account for the damping induced by phonons.
	
	In the description of the bath, the condensate is approximated without spatially varying phase. Weakening this requirement will typically result in destroying the symmetry of the integral kernel (\ref{E}), which can lead to damping mechanisms distinct to the ones derived in this work. For instance, in the case of vortices moving from the second to the third line in (\ref{RHSvortices}) becomes incorrect and an additional friction acting parallel to the vortex motion appears. This generates a contribution to the vortex transverse mutual friction coefficient $\alpha'$ as in the deterministic dissipative PVM \cite{schwarz_three-dimensional_1985,schwarz_three-dimensional_1988,sergeev_mutual_2023}. A detailed treatment of the coefficient is an interesting direction for future work.
	
	Next to the application of our central result (\ref{SELE}) to two-dimensional vortex configurations discussed in this work, other potential applications include the thermally induced decay of solitons, such as dark solitons in one dimension \cite{tsuzuki_nonlinear_1971,burger_dark_1999} and Jones-Roberts solitons in two- and three dimensions \cite{jones_motions_1982,meyer_observation_2017,baker-rasooli_observation_2025,krause_thermal_2024}.
	
	Throughout this work, we neglected decay channels that are not number conserving. In particular, the anomalous energy damping discussed in appendix \ref{AnomalousEnergDamping} may become a relevant contribution, especially at low temperatures where phonon occupations begin to dominate over free particles. Working out the damping and noise caused by this additional decay channel is a potential further direction of study.
	
	In principle, the method presented here can be extended to more complex systems, such as atomic mixtures \cite{modugno_bose-einstein_2001} and spinor condensates \cite{miesner_observation_1999}, again along the lines of the SPGPE \cite{bradley_stochastic_2014}. This could prove valuable in the study of topological excitations unique to these systems, such as domain walls \cite{son_domain_2002,kang_observation_2019}, half quantum vortices \cite{seo_half-quantum_2015}, skyrmions \cite{leslie_creation_2009,choi_observation_2012} and Ferrodark solitons \cite{yu_propagating_2022} at finite temperature.
	
	\section*{Acknowledgement}
	We thank Zain Mehdi, David Hutchinson and Xiaoquan Yu for insightful discussions. We are grateful to the Dodd-Walls Centre for Photonic
	and Quantum Technologies for financial support. NAK is supported by a University of Otago postgraduate publishing bursary.

\appendix

\section{Separation of the Hamiltonian}
\label{Hseparation}
 We remove the ground state energy $\mu$ of the total Hamiltonian (\ref{Htot}) by considering $\hat{H}_\text{tot}-\mu\hat{N}$ with the particle number operator
\begin{align}
	\begin{split}
		\hat{N}&=\int d^3\textbf{r}\hat{\Psi}_\text{tot}^\dagger(\textbf{r})\hat{\Psi}_\text{tot}(\textbf{r})\\
		&=\int d^3\textbf{r}\hat{\Psi}^\dagger(\textbf{r})\hat{\Psi}(\textbf{r})+\int d^3\textbf{r}\hat{\Phi}^\dagger(\textbf{r})\hat{\Phi}(\textbf{r})\\
		&+\int d^3\textbf{r}\hat{\Psi}^\dagger(\textbf{r})\hat{\Phi}(\textbf{r})+h.c..
	\end{split}
\end{align}
If the total particle number is conserved, $\hat{H}_\text{tot}-\mu\hat{N}$ generates the same dynamics as $\hat{H}_\text{tot}$.

We split the total Hamiltonian into a condensate, bath and interaction part. We have the condensate Hamiltonian
\begin{align}
	\label{H0}
	\begin{split}
		\hat{H}_0&=\int d^3\textbf{r}\hat{\Phi}^\dagger(\textbf{r})[H-\mu]\hat{\Phi}(\textbf{r})\\
		&+\frac{g}{2}\int d^3\textbf{r}\hat{\Phi}^\dagger(\textbf{r})\hat{\Phi}^\dagger(\textbf{r})\hat{\Phi}(\textbf{r})\hat{\Phi}(\textbf{r})\\
		&+\int d^3\textbf{r}\hat{\Phi}^\dagger(\textbf{r})2n_B(\textbf{r})g\hat{\Phi}(\textbf{r})\\
		&+\frac{g}{2}\int d^3\textbf{r}\tilde{m}_B(\textbf{r})\hat{\Phi}^\dagger(\textbf{r})\hat{\Phi}^\dagger(\textbf{r})+h.c.,
	\end{split}
\end{align}
where we included terms in the third and fourth line that account for mean-field interactions  with the bath region. In particular, we introduced an ansatz for the bath density $n_B$ and anomalous density $\tilde{m}_B$ that should fulfil
\begin{align}
	\label{nBbeta}
	n_B(\textbf{r})\simeq\langle\hat{\Psi}^\dagger(\textbf{r})\hat{\Psi}(\textbf{r})\rangle,\ \tilde{m}_B(\textbf{r})\simeq\langle\hat{\Psi}(\textbf{r})\hat{\Psi}(\textbf{r})\rangle.
\end{align}
These terms are of relevance for the Lee-Huang-Yang correction \cite{lee_eigenvalues_1957}. For the purposes of this work we will consider them as higher order corrections to the condensate dynamics and neglect the third and fourth line. We still introduced them for consistency with the following parts of the Hamiltonian.

Next, we have the bath Hamiltonian
\begin{align}
	\label{HB}
	\begin{split}
		\hat{H}_B&=\int d^3\textbf{r}\hat{\Psi}^\dagger(\textbf{r})[H+2n_0(\textbf{r})g-\mu]\hat{\Psi}(\textbf{r})\\
		&+\frac{g}{2}\int d^3\textbf{r}\hat{\Psi}^\dagger(\textbf{r})\hat{\Psi}^\dagger(\textbf{r})\tilde{m}_0(\textbf{r})g+h.c.\\
		&+\frac{g}{2}\int d^3\textbf{r}\hat{\Psi}^\dagger(\textbf{r})\hat{\Psi}^\dagger(\textbf{r})\hat{\Psi}(\textbf{r})\hat{\Psi}(\textbf{r}).
	\end{split}
\end{align}
This time we included terms for the averaged interactions with the condensate. We introduced an ansatz for the condensate density $n_0$ and anomalous density $\tilde{m}_0$ that should fulfil
\begin{align}
	\label{n0kappa}
	n_0(\textbf{r})\simeq\langle\hat{\Phi}^\dagger(\textbf{r})\hat{\Phi}(\textbf{r})\rangle,\ \tilde{m}_0(\textbf{r})\simeq\langle\hat{\Phi}(\textbf{r})\hat{\Phi}(\textbf{r})\rangle.
\end{align}
Having already removed the ground state energy $\mu$ in the Hamiltonian $\hat{H}_0$, in the context of this work we will assume that the anomalous density in the bath Hamiltonian can effectively be replaced by the density, neglecting phase variations\footnote{This is, we assume an approximately coherently populated condensate with a phase gradient $\nabla\theta$ small against the chemical potential $\hbar^2/m\nabla\theta\cdot\nabla\ll \mu$ for most of the bath region.}
\begin{align}
	\tilde{m}_0(\textbf{r})\rightarrow n_0(\textbf{r}).
\end{align}
Furthermore, we consider the interaction between particles in the bath to be a higher order correction and hence neglect the third line in (\ref{HB}).

Finally, we have the interaction Hamiltonian
\begin{align}
	\label{HI}
	\begin{split}
		\hat{H}_I&=2g\int d^3\textbf{r}[\hat{\Psi}^\dagger(\textbf{r})\hat{\Psi}(\textbf{r})-n_B(\textbf{r})][\hat{\Phi}^\dagger(\textbf{r})\hat{\Phi}(\textbf{r})-n_0(\textbf{r})]\\
		&+\frac{g}{2}\int d^3\textbf{r}[\hat{\Psi}(\textbf{r})\hat{\Psi}(\textbf{r})-\tilde{m}_B(\textbf{r})]\\
		&\times[\hat{\Phi}^\dagger(\textbf{r})\hat{\Phi}^\dagger(\textbf{r})-\tilde{m}_0^*(\textbf{r})]+h.c.\\
		&+\text{terms containing odd numbers of }\hat{\Phi}
	\end{split}
\end{align}
that contains terms dependent on $n_B,\ n_0,\ \tilde{m}_B,\ \tilde{m}_0$ (and in the third line also $\mu$) that ensure
\begin{align}
	\hat{H}_\text{tot}-\mu\hat{N}=\hat{H}_0+\hat{H}_B+\hat{H}_I+\text{const}.
\end{align}
Note that under the choices (\ref{nBbeta}) and (\ref{n0kappa}) the interaction Hamiltonian is fluctuating around zero in the sense that (neglecting terms with odd numbers of $\hat{\Phi}$) it vanishes if taking the partial trace over either bath or condensate region
\begin{align}
	\text{Tr}_B\{\hat{H}_I\}\simeq0,\ \text{Tr}_0\{\hat{H}_I\}\simeq0.
\end{align}
The interaction Hamiltonian is in this sense hence particularly small, motivating the introduction of these terms. The density operator of the full system $\rho$ then evolves according to the von Neumann equation (\ref{vonNeumann}).

\section{Derivation of the equation for $v$}
\label{vderivation}
Applying the projector $\mathcal{P}$ to the von Neumann equation (\ref{vonNeumann}) and then performing a Laplace transform we find
\begin{align}
	\label{tveq}
	s\tilde{v}-v(0)=\mathcal{L}_B\tilde{v}+\mathcal{L}_0\tilde{v}+\mathcal{P}\mathcal{L}_I\tilde{\rho}.
\end{align}
Applying $\mathcal{Q}$ to (\ref{vonNeumann}) and performing a Lapalce transform we find
\begin{align}
	s\mathcal{Q}\tilde{\rho}-\mathcal{Q}\rho(0)=\mathcal{L}_B\mathcal{Q}\tilde{\rho}+\mathcal{L}_0\mathcal{Q}\tilde{\rho}+\mathcal{Q}\mathcal{L}_I\tilde{\rho},
\end{align}
from which we conclude neglecting $\mathcal{Q}\rho(0)$
\begin{align}
	\begin{split}
		\mathcal{Q}\tilde{\rho}&=[s-\mathcal{L}_B-\mathcal{L}_0-\mathcal{Q}\mathcal{L}_I]^{-1}\mathcal{Q}\mathcal{L}_I\tilde{v}.
	\end{split}
\end{align}
In lowest order of the interaction we can ignore $\mathcal{Q}\mathcal{L}_I$ in the $[]^{-1}$ term. Plugging into (\ref{tveq}) we find
\begin{align}
	\begin{split}
		s\tilde{v}-v(0)&=\mathcal{L}_B\tilde{v}+\mathcal{L}_0\tilde{v}+\mathcal{P}\mathcal{L}_I\tilde{v}\\
		&+\mathcal{P}\mathcal{L}_I[s-\mathcal{L}_B-\mathcal{L}_0]^{-1}\mathcal{Q}\mathcal{L}_I\tilde{v}.
	\end{split}
\end{align}
Inverting the Laplace transform we find (since with (\ref{nBbeta}) $\mathcal{P}\mathcal{L}_Iv=0$)
\begin{align}
	\begin{split}
		\dot{v}&=(\mathcal{L}_B+\mathcal{L}_0)v\\
		&+\mathcal{P}\mathcal{L}_I\int_0^td\tau\exp[(\mathcal{L}_B+\mathcal{L}_0)\tau]\mathcal{Q}\mathcal{L}_Iv(t-\tau).
	\end{split}
\end{align}
Consider the second line. We can replace $v(t-\tau)\simeq\exp[-(\mathcal{L}_B+\mathcal{L}_0)\tau]v(t)$ in the same order of approximation. We conclude the equation for the evolution of $v$ (\ref{veq}).

\section{Coupling to the incoherent region}
\label{coupling}
For the second line of (\ref{veq}), we note $\mathcal{Q}=1-\mathcal{P}$. The $\mathcal{P}$ term vanishes thanks to (\ref{nBbeta}), so that we only have to consider the $1$ term. We introduce the density operators and time evolved operators
\begin{align}
	\begin{split}
		&U(\textbf{r})=\hat{\Phi}^\dagger(\textbf{r})\hat{\Phi}(\textbf{r}),\ Z(\textbf{r})=\hat{\Psi}^\dagger(\textbf{r})\hat{\Psi}(\textbf{r})-n_B(\textbf{r}),\\
		&U(\textbf{r},\tau)=e^{\mathcal{L}_0\tau}U(\textbf{r}),\ Z(\textbf{r},\tau)=e^{\mathcal{L}_B\tau}Z(\textbf{r}),\\
		&\hat{\Psi}(\textbf{r},\tau)=e^{\mathcal{L}_B\tau}\hat{\Psi}(\textbf{r}).
	\end{split}
\end{align}
For the second line in (\ref{veq}) we can then write\footnote{We make use of the assumption that non-particle conserving scattering events are of minor importance at this step. The terms with $n_0$ vanish due to the trace over the bath that is induced by $\mathcal{P}$, so that commutators of bath operators vanish.}
\begin{align}
	\label{1term}
	\begin{split}
		&-\frac{64\pi^2\hbar^2a_\text{s}^2}{m^2}\mathcal{P}\int d^3\textbf{r}_1\int d^3\textbf{r}_2\\
		&\times\int_0^td\tau\left[U(\textbf{r}_1)Z(\textbf{r}_1),\left[U(\textbf{r}_2,\tau)Z(\textbf{r}_2,\tau),v\right]\right].
	\end{split}
\end{align}
Taking the partial trace over the bath of (\ref{1term}), we have to calculate
\begin{align}
	\begin{split}
		\text{Tr}_B\{[U_1Z_1,[U_2Z_2,v]]\}&=\langle Z_1Z_2\rangle[U_1,U_2\rho_0]\\
		&+\langle Z_2Z_1\rangle[\rho_0U_2,U_1].
	\end{split}
\end{align}
Thus, the term becomes
\begin{align}
	\label{commutators}
	\begin{split}
		&-\frac{64\pi^2\hbar^2a_\text{s}^2}{m^2}\mathcal{P}\int d^3\textbf{r}_1\int d^3\textbf{r}_2\\
		&\times\int_0^td\tau([U(\textbf{r}_1),\langle Z(\textbf{r}_1)Z(\textbf{r}_2,\tau)\rangle U(\textbf{r}_2,\tau)\rho_0]\\
		&+[\rho_0\langle Z(\textbf{r}_2,\tau)Z(\textbf{r}_1)\rangle U(\textbf{r}_2,\tau),U(\textbf{r}_1)]).
	\end{split}
\end{align}

If we assume the bath to be in equilibrium and thus quantum Gaussian (we are neglecting the third line in (\ref{HB})), we can write
\begin{align}
	\begin{split}
		\langle Z(\textbf{r}_1)Z(\textbf{r}_2,\tau)\rangle&=\langle\hat{\Psi}^\dagger(\textbf{r}_1)\hat{\Psi}^\dagger(\textbf{r}_2,\tau)\rangle\langle\hat{\Psi}(\textbf{r}_1)\hat{\Psi}(\textbf{r}_2,\tau)\rangle\\
		&+\langle\hat{\Psi}^\dagger(\textbf{r}_1)\hat{\Psi}(\textbf{r}_2,\tau)\rangle\langle\hat{\Psi}(\textbf{r}_1)\hat{\Psi}^\dagger(\textbf{r}_2,\tau)\rangle.
	\end{split}
\end{align}
Similarly, we have
\begin{align}
	\begin{split}
		\langle Z(\textbf{r}_2,\tau)Z(\textbf{r}_1)\rangle&=\langle\hat{\Psi}^\dagger(\textbf{r}_2,\tau)\hat{\Psi}^\dagger(\textbf{r}_1)\rangle\langle\hat{\Psi}(\textbf{r}_2,\tau)\hat{\Psi}(\textbf{r}_1)\rangle\\
		&+\langle\hat{\Psi}^\dagger(\textbf{r}_2,\tau)\hat{\Psi}(\textbf{r}_1)\rangle\langle\hat{\Psi}(\textbf{r}_2,\tau)\hat{\Psi}^\dagger(\textbf{r}_1)\rangle.
	\end{split}
\end{align}

\section{Autocorrelations}
\label{Autocorrelations}
We calculate the autocorrelations
\begin{align}
	\label{auto1}
	\begin{split}
		&\langle\hat{\Psi}^\dagger(\textbf{r}_2',\tau)\hat{\Psi}(\textbf{r}_1')\rangle=\int \frac{d^3\textbf{k}}{(2\pi)^3}e^{i\textbf{k}\cdot(\textbf{r}_1'-\textbf{r}_2')}\\
		&\times\left[|u_\textbf{k}|^2F(\textbf{k})e^{-i\omega_k\tau}+|v_{-\textbf{k}}|^2\{F(\textbf{k})+1\}e^{i\omega_\textbf{k}\tau}\right],\\
		&\langle\hat{\Psi}(\textbf{r}_2',\tau)\hat{\Psi}^\dagger(\textbf{r}_1')\rangle=\int \frac{d^3\textbf{k}}{(2\pi)^3}e^{-i\textbf{k}\cdot(\textbf{r}_1'-\textbf{r}_2')}\\
		&\times\left[|u_\textbf{k}|^2\{F(\textbf{k})+1\}e^{i\omega_k\tau}+|v_{-\textbf{k}}|^2F(\textbf{k})e^{-i\omega_\textbf{k}\tau}\right],\\
		&\langle\hat{\Psi}^\dagger(\textbf{r}_1')\hat{\Psi}(\textbf{r}_2',\tau)\rangle=\int \frac{d^3\textbf{k}}{(2\pi)^3}e^{-i\textbf{k}\cdot(\textbf{r}_1'-\textbf{r}_2')}\\
		&\times\left[|u_\textbf{k}|^2F(\textbf{k})e^{i\omega_k\tau}+|v_{-\textbf{k}}|^2\{F(\textbf{k})+1\}e^{-i\omega_\textbf{k}\tau}\right],\\
		&\langle\hat{\Psi}(\textbf{r}_1')\hat{\Psi}^\dagger(\textbf{r}_2',\tau)\rangle=\int \frac{d^3\textbf{k}}{(2\pi)^3}e^{i\textbf{k}\cdot(\textbf{r}_1'-\textbf{r}_2')}\\
		&\times\left[|u_\textbf{k}|^2\{F(\textbf{k})+1\}e^{-i\omega_k\tau}+|v_{-\textbf{k}}|^2F(\textbf{k})e^{i\omega_\textbf{k}\tau}\right].
	\end{split}
\end{align}
We further have the anomalous autocorrelations
\begin{align}
	\label{auto2}
	\begin{split}
		&\langle\hat{\Psi}^\dagger(\textbf{r}_1)\hat{\Psi}^\dagger(\textbf{r}_2,\tau)\rangle=\int\frac{d^3\textbf{k}}{(2\pi)^3}e^{-i\textbf{k}\cdot(\textbf{r}_1-\textbf{r}_2)}\\
		&\times u_\textbf{k}v_\textbf{k}[F(\textbf{k})e^{i\omega_\textbf{k}\tau}+\{F(\textbf{k})+1\}e^{-i\omega_\textbf{k}\tau}],\\
		&\langle\hat{\Psi}(\textbf{r}_1)\hat{\Psi}(\textbf{r}_2,\tau)\rangle=\int\frac{d^3\textbf{k}}{(2\pi)^3}e^{i\textbf{k}\cdot(\textbf{r}_1-\textbf{r}_2)}\\
		&\times u_\textbf{k}v_\textbf{k}[F(\textbf{k})e^{i\omega_\textbf{k}\tau}+\{F(\textbf{k})+1\}e^{-i\omega_\textbf{k}\tau}].
	\end{split}
\end{align}

\section{Evaluation of the commutators}
\label{commutatorsevaluation}
The first commutator in (\ref{commutators}) gives
\begin{align}
	\begin{split}
		&-\frac{64\pi^2\hbar^2a_\text{s}^2}{m^2}\int d^3\textbf{r}_1\int d^3\textbf{r}_2\int \frac{d^3\textbf{k}}{(2\pi)^3}\int \frac{d^3\textbf{k}'}{(2\pi)^3}\int_0^td\tau\\
		&\times e^{i[\textbf{k}-\textbf{k}']\cdot\textbf{v}}[U(\textbf{r}_1),e^{\mathcal{L}_0\tau}U(\textbf{r}_2)\rho_0]\\
		&\times\bigg\{\left[|u_\textbf{k}|^2F(\textbf{k})e^{i\omega_k\tau}+|v_{-\textbf{k}}|^2\{F(\textbf{k})+1\}e^{-i\omega_\textbf{k}\tau}\right]\\
		&\times\left[|u_{\textbf{k}'}|^2\{F(\textbf{k}')+1\}e^{-i\omega_{\textbf{k}'}\tau}+|v_{-\textbf{k}'}|^2F(\textbf{k}')e^{i\omega_{\textbf{k}'}\tau}\right]\\
		&+u_\textbf{k}v_\textbf{k}u_{\textbf{k}'}v_{\textbf{k}'}[F(\textbf{k})e^{i\omega_\textbf{k}\tau}+\{F(\textbf{k})+1\}e^{-i\omega_\textbf{k}\tau}]\\
		&\times[F(\textbf{k}')e^{i\omega_{\textbf{k}'}\tau}+\{F(\textbf{k}')+1\}e^{-i\omega_{\textbf{k}'}\tau}]\bigg\},
	\end{split}
\end{align}
where we introduced the notation
\begin{align}
	\textbf{v}=\textbf{r}_1-\textbf{r}_2.
\end{align}
For the second commutator in (\ref{commutators}) we have
\begin{align}
	\begin{split}
		&-\frac{64\pi^2\hbar^2a_\text{s}^2}{m^2}\int d^3\textbf{r}_1\int d^3\textbf{r}_2\int \frac{d^3\textbf{k}}{(2\pi)^3}\int \frac{d^3\textbf{k}'}{(2\pi)^3}\int_0^td\tau\\
		&\times e^{i[\textbf{k}-\textbf{k}']\cdot\textbf{v}}[\rho_0e^{\mathcal{L}_0\tau}U(\textbf{r}_2),U(\textbf{r}_1)]\\
		&\times\bigg\{\left[|u_\textbf{k}|^2F(\textbf{k})e^{-i\omega_k\tau}+|v_{-\textbf{k}}|^2\{F(\textbf{k})+1\}e^{i\omega_\textbf{k}\tau}\right]\\
		&\times\left[|u_{\textbf{k}'}|^2\{F(\textbf{k}')+1\}e^{i\omega_{\textbf{k}'}\tau}+|v_{-\textbf{k}'}|^2F(\textbf{k}')e^{-i\omega_{\textbf{k}'}\tau}\right]\\
		&+u_\textbf{k}v_\textbf{k}u_{\textbf{k}'}v_{\textbf{k}'}[F(\textbf{k})e^{i\omega_\textbf{k}\tau}+\{F(\textbf{k})+1\}e^{-i\omega_\textbf{k}\tau}]\\
		&\times[F(\textbf{k}')e^{i\omega_{\textbf{k}'}\tau}+\{F(\textbf{k}')+1\}e^{-i\omega_{\textbf{k}'}\tau}]\bigg\}.
	\end{split}
\end{align}

Making use of the timescale separation $t_s\ll t_c$ discussed in section \ref{timescales}, we approximate $\int_0^td\tau\rightarrow\int d\tau/2$. This approximation also neglects the principal value, to finally derive the master equation (\ref{master}).

\section{Elastic Scattering Rate $M(0)$}
\label{ElasticScatteringRate}
In this section we calculate the elastic scattering rate $M(\textbf{v},0)$. The second and third $\delta$ function in (\ref{M}) vanishes as $\omega_\textbf{k}+\omega_{\textbf{k}'}>0$. We have
\begin{align}
	u_k^4+u_k^2v_k^2+v_k^4+u_k^2v_k^2=\frac{E_k^2}{[\hbar\omega_k]^2}
\end{align}
and
\begin{align}
	\partial_k\omega_k=\frac{k}{m}\frac{E_k}{\omega_k}
\end{align}
so that we conclude
\begin{align}
	\begin{split}
		M(\textbf{v},0)&=\frac{8\hbar^2a_\text{s}^2}{(2\pi)^3m^2}\int d^3\textbf{k}\int d^3\textbf{k}'e^{i(\textbf{k}-\textbf{k}')\cdot\textbf{v}}\\
		&\times F(\textbf{k})[1+F(\textbf{k})]\frac{E_k}{\hbar^2\omega_k}\frac{m}{k}\delta(k-k').
	\end{split}
\end{align}
For the appearing surface integrals arising due to
\begin{align}
	\int d^3\textbf{k}=\int_0^\infty k^2\int d^2\textbf{n}
\end{align}
we have
\begin{align}
	\begin{split}
		&\int d^2\textbf{n}\int d^2\textbf{n}'\cos(k(\textbf{n}-\textbf{n}')\cdot\textbf{v})\\
		&=\frac{2\pi}{kv}\int d^2\textbf{n}[\sin(kv+\textbf{k}\cdot\textbf{v})+\sin(kv-\textbf{k}\cdot\textbf{v})]\\
		&=\frac{16\pi^2}{[kv]^2}\sin(kv)^2.
	\end{split}
\end{align}
We also note
\begin{align}
	F(\textbf{k})[1+F(\textbf{k})]\frac{E_k}{\omega_k}\frac{m}{k}=-\left[\frac{m}{k}\right]^2\frac{k_BT}{\hbar}\partial_k F(k).
\end{align}
In total we hence have
\begin{align}
	M(\textbf{v},0)=-\frac{16}{\pi}\frac{a_\text{s}^2k_BT}{\hbar}\frac{1}{v^2}\int_0^\infty dk\partial_kF(k)\sin(kv)^2.
\end{align}
For energy damping the $\sin^2$ is replaced by $1/2$ \cite{krause_decay_2026}, justified by the assumption that $kv$ changes much faster than $F(k)$. As now also low energetic phonons are considered this is not a good approximation in this case. We calculate for the integral
\begin{align}
	\int_0^\infty dk\partial_kF(k)\sin(kv)^2=-v\int_0^\infty dkF(k)\sin(2vk).
\end{align}
We define
\begin{align}
	\begin{split}
		E(v)&=\frac{\hbar}{k_BT}M(v,0)\\
		&=\frac{16}{\pi}\frac{a_\text{s}^2}{v}\int_0^\infty dKF(K)\sin(2vK).
	\end{split}
\end{align}
As
\begin{align}
	\sin(2kv)=\frac{kv}{2\pi}\int d^2\textbf{n}e^{2\textbf{k}\cdot\textbf{v}}
\end{align}
we can also write this as (\ref{E}).

\section{Anomalous Energy Damping}
\label{AnomalousEnergDamping}
We calculate the decay channels stemming from the second line in (\ref{HI}). Introducing the short hands notation
\begin{align}
	\begin{split} & P_1=\hat{\Psi}(\textbf{r}_1)\hat{\Psi}(\textbf{r}_1),\ P_2=\hat{\Psi}(\textbf{r}_2,\tau)\hat{\Psi}(\textbf{r}_2,\tau),\\
	& R_1=\hat{\Phi}(\textbf{r}_1)\hat{\Phi}(\textbf{r}_1),\ R_2=\hat{\Phi}(\textbf{r}_2,\tau)\hat{\Phi}(\textbf{r}_2,\tau)
	\end{split}
\end{align}
we have along the same lines as for energy damping the contribution to the master equation (\ref{master})
\begin{align}
	\begin{split}
	&-\frac{g^2}{8\hbar^2}\int d^3\textbf{r}_1\int d^3\textbf{r}_2\int_0^t d\tau\\
	&\times\text{Tr}_B\left\{[P_1R_1^\dagger+h.c.,[P_2R_2^\dagger+h.c.,\rho_B\otimes\rho_0]]\right\}
	\end{split}
\end{align}
We are interested in comparing the importance of these terms with the considered contributions of energy damping. To this end we expect that an analogous approximation as (\ref{Momega}) will be valid at sufficiently high temperature so that we can calculate the time integral without referring to the condensate energies. We note that according to (\ref{auto1}), (\ref{auto2}) we can write\footnote{Again under neglect of the principal value.}
\begin{align}
	\label{MA}
	\begin{split}
	&\int_0^t d\tau\langle P_1P_2\rangle=\int_0^t d\tau\langle P_2P_1\rangle=\int_0^t d\tau\langle P_1P_2^\dagger\rangle\\
	&=\pi\int \frac{d^3\textbf{k}}{(2\pi)^3}\int \frac{d^3\textbf{k}'}{(2\pi)^3}e^{i[\textbf{k}-\textbf{k}']\cdot\textbf{v}}u_\textbf{k}^2v_\textbf{k}^2F(\textbf{k})\{F(\textbf{k}')+1\}\\
	&\times\delta(\omega_\textbf{k}-\omega_{\textbf{k}'})\equiv\frac{8\hbar^2}{g^2}M_A(0,\textbf{v}).
	\end{split}
\end{align}
With this, we can in lowest order of the temperature write the contribution to the master equations as (the diffusive part)
\begin{align}
	\begin{split}
	&-M_A(0)\int d^3\textbf{r}_1\int d^3\textbf{r}_2\bigg([R_1^\dagger,[R_2^\dagger,\rho_0]]+h.c.\\
	&+[R_1^\dagger,[R_2,\rho_0]]+h.c.\bigg).
	\end{split}
\end{align}
The contribution scales with $M_A$ compared to $M$ for energy damping. Both can be written as similar integrals (\ref{MA}) and (\ref{M}), respectively. The difference is the integrand of $M_A$ scales with
\begin{align}
	u_\textbf{k}^2v_\textbf{k}^2=\frac{1}{4}\left(\frac{E_k^2}{[\hbar\omega_k]^2}-1\right)
\end{align}
while the integrand for $M$ scales with
\begin{align}
	\frac{E_k^2}{[\hbar\omega_k]^2}.
\end{align}
Hence, while the anomalous energy damping can become comparable in size to energy damping, in particular in situations where low momenta phonons $k<1/\xi$ become important, the dominant mechanism is still energy damping, justifying focusing on it in the main part. A similar argumentation holds for cross terms between the first and second line of (\ref{HI}).

\section{Mutual Friction Calculations}
\label{mutualfrictioncalculations}
To calculate the right hand side of (\ref{SELE}) in the case of vortex dynamics, we note that the density can be approximated to
\begin{align}
	n(\textbf{r},t)&\simeq\Pi_ln_\text{v}(\textbf{r}-\textbf{r}_l)
\end{align}
with the single vortex core density $n_\text{v}$, that is in good approximation given by (\ref{vortexcore}). We note
\begin{align}
	\frac{\partial n(\textbf{r},t)}{\partial \textbf{r}_j(t)}=-\displaystyle\Pi_{l\neq j}n_\text{v}(\textbf{r}-\textbf{r}_l)\nabla n_\text{v}(\textbf{r}-\textbf{r}_j(t)).
\end{align}
For the dissipative part we have using that $\nabla n_\text{v}(\textbf{r}-\textbf{r}_j(t))$ is approximately zero away from the vortex position $\textbf{r}_j(t)$ (and in particular at the position of the other vortices)
\begin{align}
	\label{RHSvortices}
	\begin{split}
		&\mathcal{U}_\text{diss}\psi\\
		=&\hbar\int d^2\textbf{r}\int d^2\textbf{r}'E_2(\textbf{r}-\textbf{r}')\frac{\partial n(\textbf{r})}{\partial \textbf{r}_j}\displaystyle\sum_l\partial_t\textbf{r}_l\cdot\frac{\partial n(\textbf{r}')}{\partial\textbf{r}_l}\\
		&\simeq\hbar\int d^2\textbf{r}\int d^2\textbf{r}'E_2(\textbf{r}-\textbf{r}')\nabla n_\text{v}(\textbf{r})\partial_t\textbf{r}_j\cdot\nabla n_\text{v}(\textbf{r}')\\
		&=\hbar\int \frac{d^2\textbf{k}}{(2\pi)^2}\tilde{E}_2(\textbf{k})|\widetilde{\partial_x n_\text{v}}(\textbf{k})|^2\partial_t\textbf{r}_j
	\end{split}
\end{align}
From the second to last line we used the symmetry of $n_\text{v}$. This suggests a mutual friction coefficient of
\begin{align}
	\label{alphaEexact}
	\alpha_E=\frac{1}{2\pi n_0}\int \frac{d^2\textbf{k}}{(2\pi)^2}\tilde{E}_2(\textbf{k})|\widetilde{\partial_x n_\text{v}}(\textbf{k})|^2
\end{align}
Approximating the integral kernel by its value at the maximum of the sharp function $|\widetilde{\partial_x n_\text{v}}(\textbf{k})|^2$ \cite{mehdi_mutual_2023} we have the main text result (\ref{Vortexdamping}).

We can approximate the coefficient (\ref{alphaE}) by noting
\begin{align}
	\begin{split}
		\tilde{E}_2(1/\xi)&=8a_\text{s}^2\int du \frac{e^{-u^2/2}}{\sqrt{u^2+[l_z/\xi]^2}}F\left(\frac{\sqrt{u^2+[l_z/\xi]^2}}{2l_z}\right)\\
		&\simeq\frac{F\left(\frac{1}{2\xi}\right)}{N_\text{cut}}\tilde{\varepsilon}_2\left(\frac1{\xi}\right).
	\end{split}
\end{align}
It is (with the choice $\epsilon_\text{cut}=2\mu$ employed in \cite{mehdi_mutual_2023})
\begin{align}
	\begin{split}
		\frac{F\left(\frac{1}{2\xi}\right)}{N_\text{cut}}&=\frac{e^{\beta[\epsilon_\text{cut}-\mu]}-1
		}{e^{\beta\hbar c\frac{1}{2\xi}\sqrt{1+\frac{1}{16}}}-1}\\
		&\simeq \frac{\beta[\epsilon_\text{cut}-\mu]}{\beta
			\hbar c\frac{1}{2\xi}\sqrt{1+\frac{1}{16}}}\\
		&=\frac{2}{\sqrt{1+\frac{1}{16}}}=\frac{8}{\sqrt{17}}.
	\end{split}
\end{align}
We hence arrive at the approximation for the mutual friction coefficient given in the main text equation (\ref{alphaEapprox}).

\end{document}